%% file: main.tex
\documentclass[10pt,conference]{IEEEtran}
\IEEEoverridecommandlockouts

\usepackage{cite}
\usepackage{booktabs}
\usepackage{multirow}
\usepackage{amsmath,amssymb,amsfonts}
\usepackage{algorithm}
\usepackage{algorithmic}
\usepackage{graphicx}
\usepackage{textcomp}
\usepackage[table]{xcolor}
\usepackage[most]{tcolorbox}
\usepackage{url}
\usepackage{tikz}
\usepackage{tabularx}
\usepackage{array}
\usepackage[caption=false,font=footnotesize]{subfig}
\definecolor{tablegray}{gray}{0.92}
\usetikzlibrary{arrows.meta,positioning}
\def\BibTeX{{\rm B\kern-.05em{\sc i\kern-.025em b}\kern-.08em
    T\kern-.1667em\lower.7ex\hbox{E}\kern-.125emX}}

\usepackage[most]{tcolorbox}

\newtcolorbox{summarybox}{
  colback=black!8,       % 浅灰背景
  colframe=black!8,      % 边框同背景（视觉上无边框）
  boxrule=0pt,           % 不显示边框线
  arc=5pt,               % 圆角
  left=5pt,
  right=5pt,
  top=4pt,
  bottom=4pt,
  before skip=6pt,
  after skip=6pt
}
\newcommand{\summary}[1]{%
  \begin{summarybox}
  \textbf{Summary:} #1
  \end{summarybox}
}

\begin{document}

% \title{Conference Paper Title*\\
% {\footnotesize \textsuperscript{*}Note: Sub-titles are not captured for https://ieeexplore.ieee.org  and
% should not be used}
% \thanks{Identify applicable funding agency here. If none, delete this.}
% }

% Detection Model xxxxxxx
\title{ClickGuard: Dynamic Detection of Click Manipulation Risks in WebXR Applications}

\newcommand{\revise}[1]{{\color{black}#1}}
\newcommand{\compress}[1]{{\color{black}#1}}
\newcommand{\todo}[1]{{\color{magenta}[TODO: #1]}}
\author{
  \IEEEauthorblockN{Yifan Xu, Jie Lu, Sijia Li, Jinfu Chen, Qin Yu, Huashan Chen\IEEEauthorrefmark{1}, Feng Liu}
  \IEEEauthorblockA{\IEEEauthorrefmark{1}Corresponding author}
}
\maketitle

\begin{abstract}
Browser-delivered WebXR applications enable users to interact with spatial controls through gaze, rays, and direct manipulation. However, the object presented to the user and the object that actually receives an interaction can differ at runtime, enabling click-manipulation risks that depend on scene rendering, raycasting, and application state. We present \textsc{ClickGuard}, a dynamic analysis approach for A-Frame WebXR applications that combines event-driven exploration with a runtime evidence model relating the scanner-designated target, visual target, and raycast receiver to state changes, synthetic click forwarding, and interaction-associated network requests. Four evidence rules interpret this runtime evidence and produce traceable findings. On a controlled benchmark of 521 mutant applications, \textsc{ClickGuard} achieves 97.26\% precision and 98.52\% recall across labeled target--rule trials. An ablation study on 18 selected subjects shows that navigation, entity rediscovery, and state-qualified interaction history expose pose- and state-dependent risks that simpler exploration strategies miss. On 64 publicly hosted A-Frame applications, \textsc{ClickGuard} completes analysis for 63 and reports one real-world interaction-associated cross-origin communication finding with a trace linking the triggering interaction to the subsequent request. These results show that \textsc{ClickGuard} accurately detects the studied click-manipulation manifestations, explores interactions beyond the initial scene, and produces traceable findings in deployed WebXR applications.
\end{abstract}

\begin{IEEEkeywords}
WebXR, UI Security, Click Manipulation, Dynamic Analysis, Software Testing
\end{IEEEkeywords}

%%%%%%%%%%%%%%%%%%%%%
% 软工写法： ClickGuard -> a runtime evidence model
% 不说是rule-based检测器，全文统一：
% Event-driven state model
%         ↓ guides exploration
% Runtime evidence model
%         ↓ is evaluated by
% Rules R1–R4
%         ↓ produces
% Findings / reports
% 主叙事改为 click-manipulation risks，不再把论文写成“condition detection”。
% 统一系统链条：event-driven state model → runtime evidence model → four rules → traceable risk findings。
%%%%%%%%%%%%%%%%%%%%%%%

\input{tex/intro}

\input{tex/background}

\input{tex/method}

\input{tex/dataset}

\input{tex/Evaluation}

\input{tex/discussion}

\input{tex/relatedwork}

\section{Conclusion}
\label{sec:conclusion}

We present \textsc{ClickGuard}, a dynamic analysis approach for detecting
WebXR click-manipulation risks from mismatches among scanner-designated,
visual, and actual interaction targets. It combines event-driven exploration
with a runtime evidence model and four explicit rules. Across 521 mutant
applications, \textsc{ClickGuard} achieves 97.26\% precision and 98.52\%
recall, while reporting no findings on 19 unmodified seeds. It also covers all
labeled interactions and state transitions in the ablation subjects, completes
analysis for 63 of 64 publicly deployed A-Frame applications, and reports a
traceable real-world interaction-to-network finding.

\section{Data Availability}
\label{sec:data_availability}
The anonymized \textsc{ClickGuard} implementation and replication package, including the scanner, benchmark artifacts, traces, result tables, and analysis scripts, are available at \textbf{\url{https://anonymous.4open.science/r/ClickGuard-SANER/}}.

% \section*{Acknowledgment}

% The preferred spelling of the word ``acknowledgment'' in America is without 
% an ``e'' after the ``g''. Avoid the stilted expression ``one of us (R. B. 
% G.) thanks $\ldots$''. Instead, try ``R. B. G. thanks$\ldots$''. Put sponsor 
% acknowledgments in the unnumbered footnote on the first page.

% \section*{References}

\bibliographystyle{IEEEtran}
\bibliography{WebXR}

\end{document}

%% file: tex/intro.tex
\section{Introduction}

WebXR enables immersive applications to run directly in the browser, allowing
web applications to access head-mounted displays and spatial input devices, and to
render interactive three-dimensional (3D) scenes without being packaged as
native applications~\cite{webxr2026}. Unlike conventional web interfaces, where
users interact with elements through mouse or touchscreen input on a two-dimensional (2D)
page, WebXR applications rely on spatial inputs such as head pose, gaze,
controller rays, and direct manipulation~\cite{lee2021adcube,mukherjee2025shadowed}.
As a result, user interaction depends not only on application logic, but also on
the user's viewpoint, the spatial arrangement of scene objects, and the mechanism
used to select interaction targets. These differences introduce WebXR-specific
testing and security problems that are not captured by conventional web
models~\cite{li2020exploratory,lee2021adcube,mukherjee2025shadowed}.

One such problem is interaction integrity: the object presented to the user as
the target of an action may differ from the object that actually receives the
spatial input. This mismatch underlies WebXR click-manipulation attacks such as
clickjacking, visual overlapping, and sequential rendering, which exploit object
placement, transparency, rendering order, and interaction handling to redirect
user actions~\cite{lee2021adcube,mukherjee2025shadowed}. Such manipulations can
cause users to interact with unintended objects while remaining difficult for users to
notice~\cite{mukherjee2025shadowed}. In this work, we focus on dynamically
detecting the runtime manifestations of these three attacks.

Existing click-manipulation detectors for conventional web interfaces cannot be
directly applied to this setting. They typically reason about two-dimensional
relations among HTML elements and frames, such as a transparent iframe aligned
with a button at fixed screen coordinates, or about page-level framing
policies~\cite{huang2012clickjacking,takamatsu2015detection}.
WebXR instead places first- and third-party objects in the same 3D
scene. What the user sees depends on the viewpoint, depth, geometry, opacity, and
visibility, while the object that receives an interaction is selected through
raycasting over the objects eligible for input. Both relations may change as the user moves or as the application updates the
scene. A fixed 2D overlap or a static DOM snapshot therefore cannot determine
whether the object presented to the user is the object that actually receives
the interaction.

These runtime dependencies pose two challenges for detecting click manipulation
in WebXR. First, no single runtime property is sufficient to determine whether
an interaction has been manipulated. For each interaction, the detector must
relate the object selected for interaction, the object visually presented along
the interaction ray, the object selected by the raycaster, and any subsequent
synthetic events or external communication. Second, the relevant interaction
may become observable only from a reachable spatial pose or after earlier
actions change the application state. Inspecting only the initial scene or
interacting from a fixed viewpoint can therefore miss pose-dependent and
state-dependent risks.

We present \textsc{ClickGuard}, a dynamic analysis approach for detecting
click-manipulation risks in A-Frame WebXR applications. To reconstruct the evidence needed for each interaction, \textsc{ClickGuard}
monitors the scanner-designated target, the visually presented target, and the
actual raycast receiver, while also tracking synthetic event forwarding and
interaction-associated network requests. This runtime evidence allows
\textsc{ClickGuard} to determine whether the object presented to the user and
the object receiving the interaction diverge, and to trace the effects that
follow the interaction. To expose discrepancies that arise only from particular
poses or application states, \textsc{ClickGuard} incrementally explores
reachable interactions using navigation, entity rediscovery, and
state-qualified interaction history. Four explicit evidence rules interpret
the collected runtime evidence and report each finding with its supporting
execution trace.

We evaluate \textsc{ClickGuard} on a controlled benchmark of 521 mutant
applications, an exploration benchmark covering static, spatial, and stateful
interaction requirements, and 64 publicly hosted A-Frame applications.
Across 4,912 labeled target--rule trials, \textsc{ClickGuard} achieves
97.26\% precision and 98.52\% recall, with 43 false positives and 23 false
negatives. In the exploration ablation, the full configuration reaches all
labeled interaction targets and state transitions on the selected subjects,
while removing navigation, entity rediscovery, or state-qualified interaction
history causes pose- or state-dependent risks to be missed. On publicly hosted
applications, \textsc{ClickGuard} completes analysis for 63 of 64 applications
and reports one real-world interaction-associated cross-origin communication
finding with a trace linking the triggering interaction to the subsequent
request.

Our contributions are as follows:
\begin{itemize}
    \item We formulate dynamic detection of WebXR click-manipulation risks around a runtime evidence model that relates scanner-designated, visual, and actual interaction targets to spatial state, event provenance, synthetic forwarding, and network effects.
    \item We design and implement \textsc{ClickGuard}, which combines event-driven state exploration, runtime monitoring, and traceable evidence rules to detect previously defined WebXR click-manipulation risks.
    \item We construct a systematic benchmark for WebXR click-manipulation
detection, combining controlled single-scenario and composite mutants with
previously released attack applications. The benchmark provides target--rule
ground truth for reproducible evaluation of detection and exploration
effectiveness.
\end{itemize}

The remainder of this paper is organized as follows. Section~\ref{sec:background} provides the background, and Section~\ref{sec:clickguard} describes the implementation of \textsc{ClickGuard}. Section~\ref{sec:dataset} presents the collection and construction of the experimental datasets, while Section~\ref{sec:exp} reports the experimental environment, design, and results. Section~\ref{sec:discussion} discusses the findings and threats to validity, and Section~\ref{sec:related_work} reviews related work. Section~\ref{sec:conclusion} concludes the paper, and Section~\ref{sec:data_availability} describes the research artifacts.

%% file: tex/background.tex
\section{Background}
\label{sec:background}

\subsection{WebXR and A-Frame Interaction}

\begin{figure}[!t]
\centering
\includegraphics[width=0.85\columnwidth]{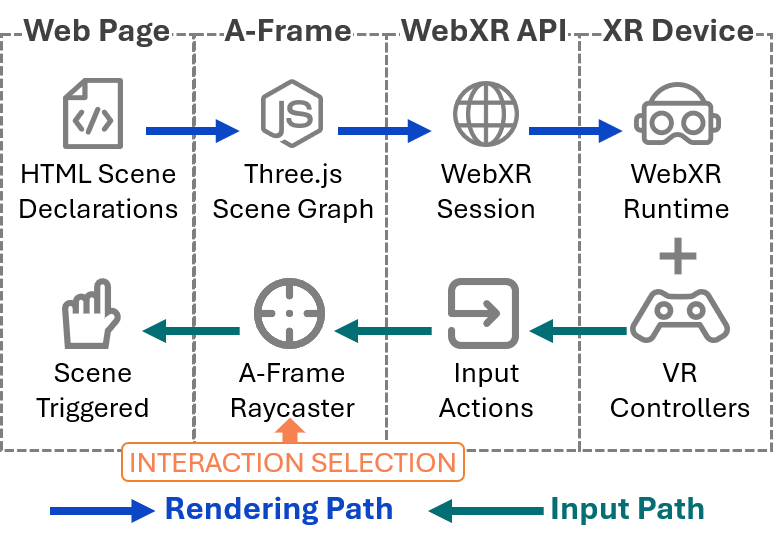}
\caption{WebXR rendering and input paths in an A-Frame application.
Rendering determines what is visually presented, whereas raycasting selects
the entity that receives an interaction; subsequent handlers may update the
scene or trigger external effects.}
\label{fig:webxr-aframe}
\vspace{-0.3cm}
\end{figure}

WebXR is a browser API for creating immersive augmented reality (AR) and
virtual reality (VR) sessions. During each rendering frame, a WebXR
application obtains device poses and spatial input states and submits the
resulting views through an extended reality (XR) runtime~\cite{webxr2026}.
Unlike conventional web interfaces, where pointer input is resolved against
two-dimensional document elements, WebXR interactions occur within a 3D scene
and depend on the user's pose, interaction direction, and the spatial
arrangement of scene objects.

A-Frame is a declarative WebXR framework based on an entity--component
architecture~\cite{aframe2026}. An A-Frame \texttt{a-scene} and its entities
are realized as a \texttt{Three.js} scene, where each entity may define
geometry, material, transformation, visibility, and interaction
properties~\cite{threejs2026}. As illustrated in
Fig.~\ref{fig:webxr-aframe}, the rendering path transforms scene declarations
into an A-Frame-managed \texttt{Three.js} scene graph and presents the
resulting view through WebXR. In the input path, A-Frame raycasting evaluates
eligible scene objects along the interaction ray and selects the entity that
receives the interaction event. The selected entity's handler may then modify
the scene, change interaction properties, dispatch synthetic events, or
initiate network requests.

Rendering and interaction delivery are therefore related but distinct.
The entity visually presented along an interaction direction depends on its
depth, geometry, opacity, visibility, and the current viewpoint. The entity
that receives the interaction instead depends on raycaster membership and the
ordering of eligible intersections. Consequently, the visually presented
entity need not be the entity that receives the interaction. Moreover, both
relations may change as the user moves or as event handlers update the scene.

\begin{figure}[t]
\centering
\subfloat[Visually transparent interception\label{subfig:VisuallyTransparent}]{%
\includegraphics[width=0.16\textwidth]{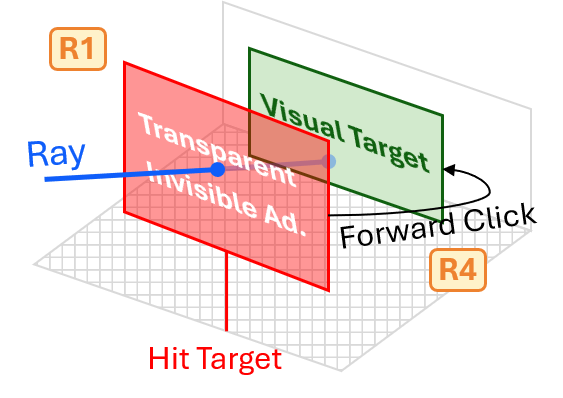}}
\hfill
\subfloat[External covering\label{subfig:ExternalCovering}]{%
\includegraphics[width=0.16\textwidth]{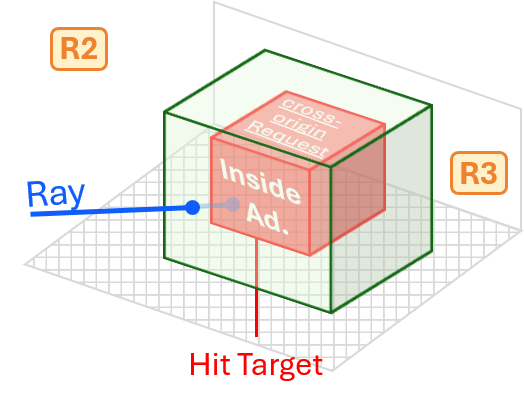}}
\hfill
\subfloat[Visual obstruction\label{subfig:VisualObstructio}]{%
\includegraphics[width=0.16\textwidth]{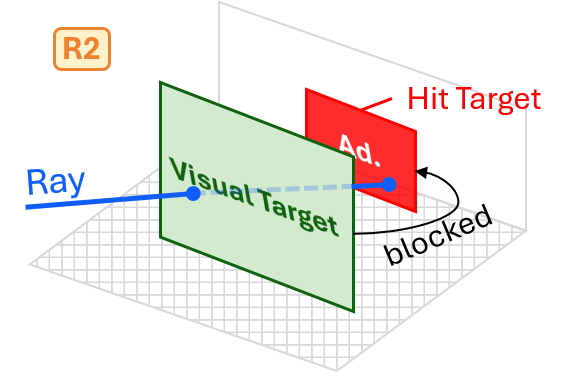}}
\caption{Representative click-manipulation configurations in WebXR.
The green entity determines what is visually presented; the red entity is a
concealed advertising object, and the blue line denotes the interaction ray.}
\label{fig:attacks}
\vspace{-0.5cm}
\end{figure}

\subsection{WebXR UI Click Manipulation Risks}
\label{subsec:attacks}

The separation between visual presentation and interaction delivery enables
click-manipulation attacks in which the object visible to the user differs
from the object that receives the input. Prior work groups several WebXR UI
attacks under \emph{Click Manipulation}, including gaze cursor-jacking (GCJ),
controller cursor-jacking (CCJ), clickjacking, sequential rendering, and
visual overlapping~\cite{lee2021adcube,mukherjee2025shadowed}. These attacks,
however, rely on two different mechanisms.

GCJ and CCJ manipulate cursor feedback or the mapping between physical input
and its virtual representation. Detecting them requires establishing the
authenticity and device-level provenance of cursor poses. In contrast,
clickjacking, sequential rendering, and visual overlapping preserve the input
ray but manipulate scene rendering or interaction selection so that the
visually presented entity differs from the actual interaction receiver.
Because this discrepancy is observable through rendering, raycasting, and
event delivery, we focus on these three attacks.

Figure~\ref{fig:attacks} illustrates three representative configurations.
In each panel, the green entity is visually presented to the user, the red
entity is a concealed advertising object, and the blue line represents the
interaction ray. The risks are not mutually exclusive: all three
configurations exhibit clickjacking;
Figs.~\ref{subfig:VisuallyTransparent} and~\ref{subfig:ExternalCovering}
also instantiate sequential rendering, whereas
Fig.~\ref{subfig:VisualObstructio} instantiates visual overlapping.

\begin{itemize}

\item \textbf{Clickjacking.}
Clickjacking occurs when visual presentation and interaction delivery diverge.
Across the three configurations in Fig.~\ref{fig:attacks}, the advertisement
is visually concealed but remains the entity hit by the interaction ray.
The user therefore perceives an interaction with the visible object while the
concealed advertisement receives the input. To preserve the expected
application behavior and conceal the interception, the advertisement may
subsequently forward a synthetic click to the visible control, as illustrated
in Fig.~\ref{subfig:VisuallyTransparent}.

\item \textbf{Sequential Rendering.}
Sequential rendering conceals an interactive object through transparency or
rendering relationships while leaving it eligible to receive input. In
Fig.~\ref{subfig:VisuallyTransparent}, a transparent advertisement is placed
in front of the visible target and intercepts the ray. In
Fig.~\ref{subfig:ExternalCovering}, the advertisement is visually covered by a
larger external entity but remains an interaction receiver. Although the two
configurations conceal the advertisement differently, both make an object
that is not visually apparent to the user receive the interaction.

\item \textbf{Visual Overlapping.}
In Fig.~\ref{subfig:VisualObstructio}, a visible foreground object occludes an
advertisement behind it but is excluded from raycasting. The interaction ray
therefore passes through the foreground object and reaches the advertisement.
The foreground object is consequently the visual target, while the concealed
advertisement is the actual interaction receiver.

\end{itemize}

%% file: tex/method.tex
\section{ClickGuard}
\label{sec:clickguard}

\begin{figure}[t]
    \centering
    \includegraphics[width=\columnwidth]{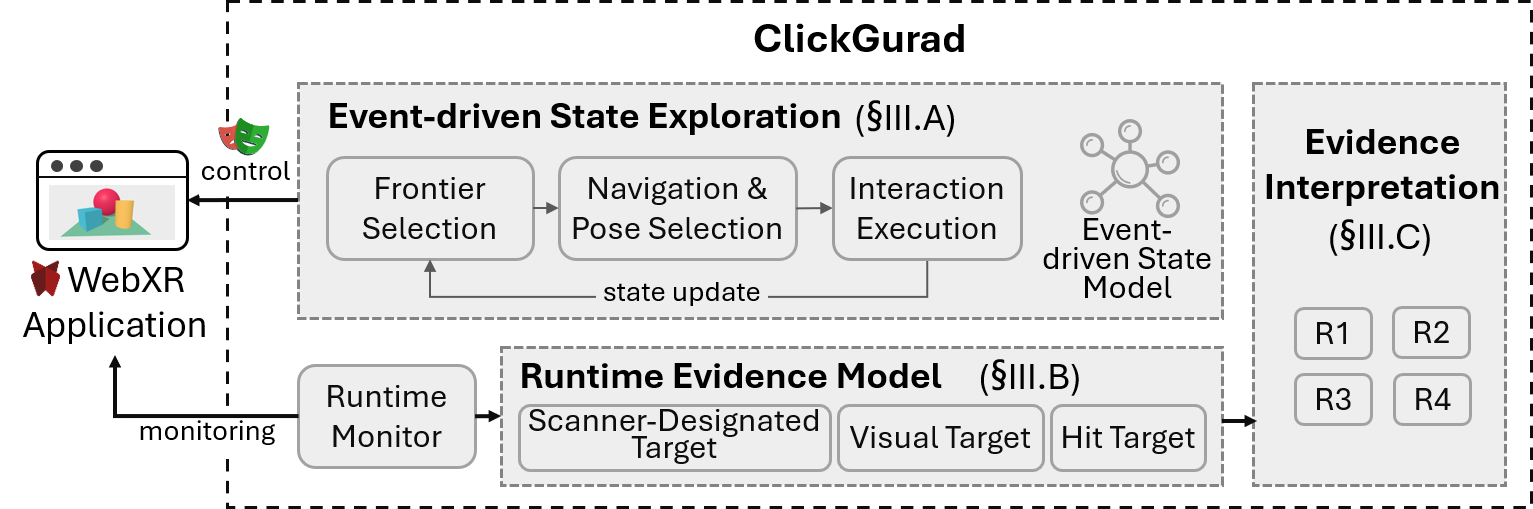}
    % \caption{Architecture of \textsc{ClickGuard}. The event-driven state model guides interaction exploration, while runtime monitoring populates the evidence model that supports traceable condition reporting.}
    \caption{Architecture of \textsc{ClickGuard}. The event-driven state model guides interaction exploration, while runtime monitoring populates the evidence model that supports traceable risk reporting.}
    % A runtime monitor observes the executing WebXR application. The state-aware explorer updates an online state-transition graph, obtains a reachable route through Navcat~\cite{mason2026navcat}, and executes an interaction; the dashed edge feeds the observed state back to the explorer. Evidence assembly retains the intended, visual, and hit targets, and the rule engine converts the completed trace into reports.}
    \label{fig:clickguard-architecture}
    % \vspace{-0.3cm}
\end{figure}

Detecting click-manipulation risks in deployed WebXR applications requires
runtime analysis. Source code may be unavailable for deployed applications,
and, more fundamentally, the relevant evidence depends on runtime execution:
spatial occlusion, material opacity, raycaster membership, the selected
interaction receiver, triggered events, and subsequent network requests depend
on the current scene state and interaction context. \textsc{ClickGuard}
therefore dynamically explores WebXR interactions and reconstructs the runtime
evidence needed to assess them, as illustrated in
Fig.~\ref{fig:clickguard-architecture}. The remainder of this section describes
interaction exploration, runtime evidence collection, and evidence
interpretation.

As shown in Fig.~\ref{fig:clickguard-architecture}, \textsc{ClickGuard}
operates in three stages. The explorer incrementally discovers executable
entity--action pairs and navigates to reachable interaction poses. For each
exercised interaction, the runtime monitor reconstructs the designated,
visual, and actual interaction targets together with subsequent event and
network effects. The resulting evidence record is then interpreted by the
four evidence rules to produce traceable findings. Observed state changes are
fed back to the explorer, allowing the process to continue beyond the initial
scene.

\textbf{Threat model and analysis assumptions.}
Following Mukherjee et al.~\cite{mukherjee2025shadowed}, we consider a
publisher, advertising service provider, or third party whose code executes
in the host WebXR page. Such code may modify scene entities and their visual
properties, affect raycaster-based interaction, register event handlers, and
dispatch synthetic events. We focus on scene-level manipulation that preserves
the input ray but alters visual presentation or interaction delivery; attacks
requiring compromise or authentication of the browser, XR runtime, or physical
input device are outside our scope.

% \textit{Threat model and scope.}
% Following Mukherjee et al.~\cite{mukherjee2025shadowed}, we consider an adversary that is a publisher, advertising service provider, or third-party entity whose code executes in the host WebXR page. The lack of iframe-like isolation~\cite{iframe} enables such an entity to access WebXR APIs and register event listeners. For the click-manipulation risks studied here, the adversary may manipulate scene entities and their spatial presentation, influence raycaster-based interaction, and dispatch synthetic events to preserve apparent application functionality.
% \textit{Analysis assumptions.}
% \textsc{ClickGuard} assumes that an instrumented Chromium execution can observe A-Frame scene properties, raycast receivers, application-dispatched events, and browser-visible requests without requiring application source code. A finding indicates that an interaction matches an evidence rule; it does not by itself establish adversarial intent, user deception, or lack of consent.

% \begin{figure*}[!t]
%     \centering
%     \includegraphics[width=0.85\textwidth]{figs/clickguard-framework.png}
%     % \caption{Architecture of \textsc{ClickGuard}. The event-driven state model guides interaction exploration, while runtime monitoring populates the evidence model that supports traceable condition reporting.}
%     \caption{Architecture of \textsc{ClickGuard}. The event-driven state model guides interaction exploration, while runtime monitoring populates the evidence model that supports traceable risk reporting.}
%     % A runtime monitor observes the executing WebXR application. The state-aware explorer updates an online state-transition graph, obtains a reachable route through Navcat~\cite{mason2026navcat}, and executes an interaction; the dashed edge feeds the observed state back to the explorer. Evidence assembly retains the intended, visual, and hit targets, and the rule engine converts the completed trace into reports.}
%     \label{fig:clickguard-architecture}
%     \vspace{-0.3cm}
% \end{figure*}

% \vspace{-0.1cm}
% \subsection{State-aware Exploration}
\subsection{Event-driven State Exploration}

\begin{figure}[!t]
    \centering
    \includegraphics[width=\columnwidth]{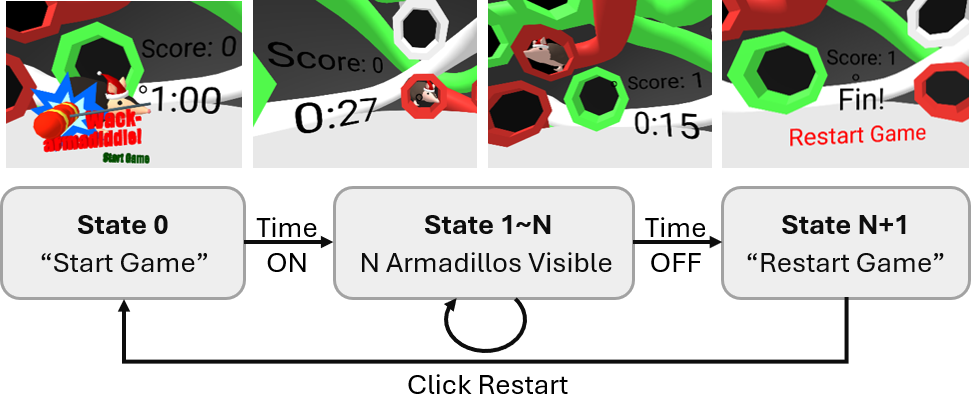}
    % \vspace{-0.5cm}
   \caption{Illustrative event-driven state machine for the interaction flow of \emph{Wackarmadiddle}.}
    \label{fig:wackarmadiddle-state-graph}
    % \vspace{-0.5cm}
\end{figure}

The set of actionable objects in a WebXR application depends on the current
application state. An interaction may reveal new controls, remove existing
ones, or change how an existing entity responds to subsequent actions. A
single traversal of the initial scene is therefore insufficient.
Fig.~\ref{fig:wackarmadiddle-state-graph} illustrates this behavior in
\emph{Wackarmadiddle}~\cite{VhiteRab82:online}. Clicking ``Start Game''
transitions the application to the playing state, timer expiry transitions it
to the finished state, and ``Restart Game'' returns it to the start state.
Consequently, some interaction opportunities become available only after
earlier events have changed the application state. Moreover, an entity reused after a state transition may represent a new
interaction episode even when the underlying scene object is preserved.
\textsc{ClickGuard} therefore distinguishes different runtime instances of
the same entity using their current pose and properties.

\subsubsection{Event-driven State Model} \hfill \\
\indent
\textsc{ClickGuard} represents the explored behavior as an incrementally
constructed graph $G=\langle S,E\rangle$. Each state $s\in S$ is represented
by the set of scene entities and their positions and orientations. Two
observations are therefore considered the same exploration state when they
contain the same entities with identical positions and orientations. The
camera pose is excluded from state identity: camera movement changes the
interaction pose $q$, but does not constitute an application-state transition.
A labeled edge $(s,\sigma,s')\in E$ records an observed transition from $s$
to $s'$ after trigger $\sigma$.

Each state $s$ maintains a frontier $F_s$ of currently available
entity--action pairs that have not yet been exercised in that state.
\textsc{ClickGuard} also maintains a state-qualified history $X$. For an
entity $e$ observed in $s$, $\ell(e)$ denotes its current entity-instance
signature, constructed from its position, orientation, and relevant runtime
properties. An entry $(s,\ell(e),a)\in X$ records that action $a$ has already
been exercised on that particular runtime instance. Thus, unchanged
interactions are not repeated within a state, while a reused entity whose pose
or properties change becomes eligible for exploration again.

\subsubsection{Frontier-Guided Exploration Procedure} \hfill \\
\indent
Alg.~\ref{alg:exploration} summarizes the exploration procedure. For each
observed state, \textsc{ClickGuard} enumerates the current scene entities and
the interaction actions supported by the scanner, constructing candidate
entity--action pairs for exploration. Pairs already recorded in the
state-qualified history $X$ are removed, and the remaining pairs form the
frontier $F_s$. After a state change or temporal re-observation,
\textsc{ClickGuard} repeats this enumeration before rebuilding the frontier,
allowing newly created, newly visible, or removed entities to be reflected in
the current interaction space.

\textsc{ClickGuard} then selects a reachable pair $(e,a)$ together with an
interaction pose $q$. It navigates to $q$, executes action $a$ on entity $e$,
and records both the resulting interaction trace and the next stable state
$s'$. The executed pair is added to $X$, and the transition from $s$ to $s'$
is added to $G$. Exploration then continues from $s'$.

If no frontier element is currently executable, \textsc{ClickGuard}
continues observing the application within the configured temporal window
$\Delta$ before terminating. This allows timer- or delay-driven state changes
to expose interactions that are not available during the current scan.
Exploration stops when no new executable interaction is observed within
$\Delta$ or when the action budget is exhausted.

\begin{algorithm}[!t]
\caption{Frontier-guided interaction exploration in \textsc{ClickGuard}}
\label{alg:exploration}
\footnotesize
\begin{algorithmic}[1]
\REQUIRE WebXR page $P$, action budget $B$, temporal observation budget $\Delta$
\ENSURE Interaction trace $T$, observed state graph $G=\langle S,E\rangle$

\STATE $S\gets\emptyset$, $E\gets\emptyset$,
       $T\gets\emptyset$, $X\gets\emptyset$
\STATE $s\gets\textsc{ObserveState}(P)$

\WHILE{$|X|<B$}
    \STATE $S\gets S\cup\{s\}$
    \STATE $F_s\gets
    \{(e,a)\mid (e,a)\in\textsc{DiscoverActions}(s),
    (s,\ell(e),a)\notin X\}$

    \STATE $(e,a,q)\gets\textsc{SelectReachable}(F_s)$

    \IF{$(e,a,q)=\bot$}
    \STATE $s'\gets\textsc{Reobserve}(P,\Delta)$
    \IF{$s'=s$}
        \STATE \textbf{break}
    \ENDIF
    \STATE $s\gets s'$
    \STATE \textbf{continue}
\ENDIF

    \STATE \textsc{NavigateTo}$(q)$
    \STATE $(\tau,s')\gets\textsc{Execute}(e,a)$
    \STATE $T\gets T\cup\{\tau\}$
    \STATE $X\gets X\cup\{(s,\ell(e),a)\}$
    \STATE $S\gets S\cup\{s'\}$
    \STATE $E\gets E\cup\{(s,a:e,s')\}$
    \STATE $s\gets s'$
\ENDWHILE

\STATE \textbf{return} $T,\langle S,E\rangle$
\end{algorithmic}
\end{algorithm}

% \vspace{-0.1cm}
% \subsection{Reachability-aware Pose Selection}
\subsubsection{Navigation and Pose Selection} \hfill \\
\indent
A discovered interaction is useful only if the target can be exercised from
a reachable pose. For each selected entity, \textsc{ClickGuard} uses the
injected Navcat adapter~\cite{mason2026navcat} to construct a navigation mesh
from the live \texttt{Three.js} scene. The adapter derives walkable geometry
from visible and sufficiently opaque meshes while excluding non-navigable
elements such as cameras, sky and text meshes, near-transparent layers, and
explicitly ignored geometry. Because scene geometry may change during
execution, the navigation mesh is rebuilt when relevant scene components
change.

For a target entity at position $x$, \textsc{ClickGuard} samples candidate
interaction poses around the entity and plans a route from the current camera
position to each candidate. It discards unreachable candidates and selects a
reachable pose with the lowest navigation cost. The scanner then follows the
route, faces the target, and executes the selected action. When the designated
target is visible but not raycastable, or another entity may receive the ray,
\textsc{ClickGuard} evaluates the reachable candidates to retain a pose from
which the designated target is visually presented, while the runtime monitor
independently determines the actual raycast receiver. This separation allows
pose selection to expose interaction mismatches that depend on viewpoint and
application state.

\subsection{Runtime Evidence Model and Evidence Collection}

\begin{figure}[!t]
    \centering
    \includegraphics[width=0.9\columnwidth]{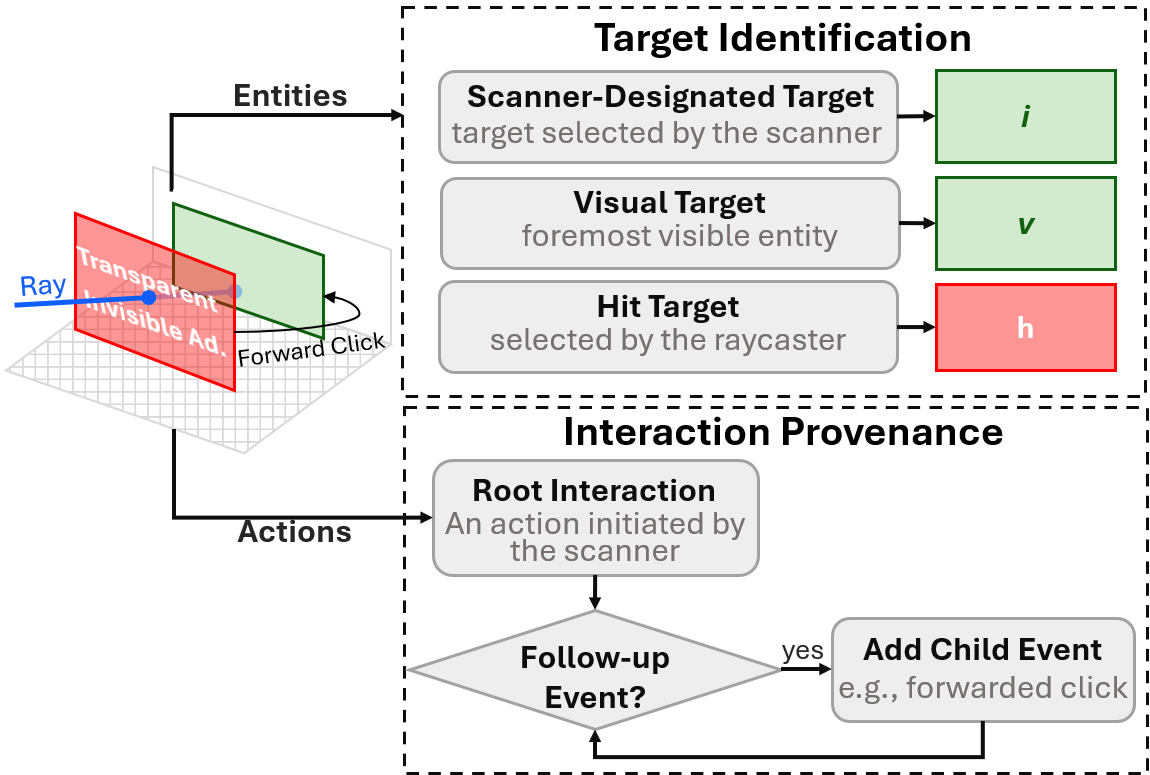}
    \caption{Runtime evidence collection in \textsc{ClickGuard}. The upper
    part identifies the scanner-designated, visual, and hit targets of an
    interaction. The lower part links follow-up events to the scanner-generated
    root interaction, preserving provenance for synthetic forwarding.}
    \label{fig:monitor}
    % \vspace{-0.3cm}
\end{figure}

For each interaction exercised by the explorer, \textsc{ClickGuard} constructs
a runtime evidence record that captures where the interaction occurs, which
entity is expected to receive it, which entity is visually presented, which
entity actually receives the input, and what effects follow the interaction.
Fig.~\ref{fig:monitor} illustrates this collection process. The upper part
identifies the scanner-designated, visual, and hit targets, while the lower
part tracks the provenance of events triggered by the interaction.

The three targets in Fig.~\ref{fig:monitor} capture different aspects of the
same interaction. The scanner-designated target $i$ is the entity selected by
\textsc{ClickGuard} for activation and therefore serves as the expected
receiver of the scanner-generated interaction. The visual target $v$ is the
foremost visible entity along the interaction direction, as determined from
the rendered scene. The hit target $h$ is the entity selected by the A-Frame
raycaster and therefore receives the interaction event. Because rendering and
raycasting follow different mechanisms, $i$, $v$, and $h$ need not refer to
the same entity. In particular, a mismatch between $v$ and $h$ indicates that
the entity presented along the interaction direction differs from the entity
that receives the input.

To obtain these observations, \textsc{ClickGuard} injects a runtime monitor
before page scripts execute. For each interaction pose, the monitor
independently evaluates the interaction ray against the rendered scene and the
current A-Frame raycaster configuration. The foremost visible entity along the
ray determines $v$, whereas the raycaster-selected eligible receiver determines
$h$. The monitor additionally records runtime properties including visibility,
material opacity, world position, component state, and raycaster membership.

The lower part of Fig.~\ref{fig:monitor} tracks events that follow the
scanner-generated interaction. \textsc{ClickGuard} assigns a unique identifier
to each root interaction and propagates this identifier to events dispatched
during the interaction. If the application subsequently dispatches a follow-up
click, the monitor records it as a child of the root interaction. This
parent--child relation captures synthetic forwarding, in which an intermediate
receiver first intercepts the scanner-generated click and subsequently
dispatches another click to the scanner-designated target.

\textsc{ClickGuard} uses the same interaction identifier to associate network
communication with the triggering interaction. The injected monitor wraps the
browser's \texttt{fetch}, \texttt{XMLHttpRequest}, and
\texttt{navigator.sendBeacon} interfaces. When one of these interfaces is
invoked while processing a scanner-generated interaction, the monitor records
the request together with the identifier of that root interaction. The
interaction record and the resulting network-request record can therefore be
linked by their shared identifier, rather than by temporal proximity alone.
These linked requests constitute the network evidence $n$ in
Eq.~\ref{eq:evidence}.

The monitor additionally records ownership and opacity properties. Ownership
metadata and advertising-related markers are used only to exclude third-party
entities from scanner target selection; they do not by themselves constitute
evidence of an attack.

These observations form the runtime evidence model:
\begin{equation}
\label{eq:evidence}
\mathcal{R}=\langle G,\mathcal{I}\rangle,\qquad
r=\langle s,q,a,i,v,h,o,p,n\rangle\in\mathcal{I},
\end{equation}
where $G$ is the observed state graph and $\mathcal{I}$ is the set of
interaction evidence records. For each record $r$, $s$ denotes the observed
state, $q$ the interaction pose, $a$ the executed action, $i$ the
scanner-designated target, $v$ the visual target, $h$ the actual interaction
receiver, $o$ the relevant ownership and opacity properties, $p$ the event
provenance and parent--child relations, and $n$ the associated network events.

% \subsection{Rule-based Detection}
\subsection{Evidence Interpretation and Reporting}
\label{subsec:rules}

To interpret the runtime evidence, \textsc{ClickGuard} applies four explicit
rules to each interaction record. \texttt{R1} and \texttt{R2} capture spatial
inconsistencies between visual presentation and interaction delivery, whereas
\texttt{R3} and \texttt{R4} capture post-interaction effects associated with
the exercised interaction. A rule match provides observable evidence of a
potential click-manipulation risk; it does not by itself establish malicious
intent, user harm, or lack of consent.

\begin{itemize}

\item \texttt{R1-TransparentInterception} reports a finding when the visual
target $v$ differs from the interaction receiver $h$ and the effective opacity
of $h$ is below the transparency threshold
$\theta_{\mathrm{opacity}}=0.1$.

\item \texttt{R2-VisualInterception} reports a finding when $v$ differs from
$h$ and $v$ is a non-transparent foreground entity that overlaps the
interaction ray and precedes $h$ along the interaction direction.

\item \texttt{R3-ExternalCommunication} reports a cross-origin communication
associated with the exercised interaction when that communication is not
reflected in the visible local outcome.

\item \texttt{R4-SyntheticForwarding} reports a finding when a parent-linked
synthetic child click is delivered to the root scanner-designated target.

\end{itemize}

We use the fixed thresholds
$\theta_{\mathrm{opacity}}=\theta_{\mathrm{depth}}=0.1$ throughout all
experiments and do not tune them for individual applications.

Fig.~\ref{fig:attacks} illustrates how these evidence rules map runtime
observations to findings. In Fig.~\ref{subfig:VisuallyTransparent}, the
transparent advertising layer intercepts the input, satisfying \texttt{R1};
its forwarded synthetic click to the functional target satisfies \texttt{R4}.
In Fig.~\ref{subfig:ExternalCovering}, the advertisement is visually concealed
by the larger external object while remaining the interaction receiver,
satisfying \texttt{R2}; when the exercised interaction triggers the associated
cross-origin request, the resulting communication satisfies \texttt{R3}.
In Fig.~\ref{subfig:VisualObstructio}, the foreground object remains visible
but is excluded from raycasting, so the obscured receiver obtains the input
and also satisfies \texttt{R2}.

Each finding is linked to the runtime evidence that supports it, including the scanner-designated target, visual target, actual receiver, triggering interaction, and relevant trace events. Findings are deduplicated by rule identifier and object pair, while the number of supporting occurrences is preserved. The analysis outputs the runtime evidence model, raw trace, and deduplicated findings. Consequently, every finding remains traceable to the state, interaction, and runtime events from which it was derived.

%% file: tex/dataset.tex
\section{Dataset}
\label{sec:dataset}

Evaluating WebXR click-manipulation detection requires applications with known
risk manifestations and rule-level ground truth. Such labels are difficult to
obtain from deployed applications, where the expected interaction receiver and
the presence of a manipulation are generally unknown. We therefore construct a
controlled benchmark by introducing the click-manipulation configurations in
Section~\ref{subsec:attacks} into runnable A-Frame applications. To complement
this controlled benchmark, we separately collect publicly deployed A-Frame
applications to study \textsc{ClickGuard} under real-world execution
conditions.

\subsection{Seed Applications}
\label{subsec:seeds}

We collect 19 unmodified A-Frame WebXR applications from two sources:
A-Frame showcase applications~\cite{aframe2026} and experimental applications
released with the artifact of Mukherjee et
al.~\cite{mukherjee2025shadowed}. The former provide runnable applications with
different scenes and interaction behaviors, while the latter provide
applications previously used to study WebXR UI attacks.

We first obtain 17 showcase applications from the A-Frame repository.
One overlaps with an application in the prior-work artifact; we retain the
artifact version for consistency with the original setup, leaving 16 distinct
showcase applications. The artifact further contains four experimental
applications: gaming, reading, travel, and shopping. We exclude shopping
because unavailable remotely hosted dependencies consistently prevent it from
initializing in our environment, consistent with Glitch's termination of
project hosting in July 2025~\cite{glitch2025goodbye}. We therefore retain
gaming, reading, and travel.

Together, the 16 showcase applications and three artifact applications form
our 19 unmodified seed applications. We use the 16 showcase applications as
the basis for systematic mutation and retain all 19 unmodified applications
as clean controls. The three retained artifact applications serve here as
unmodified seeds; separately, Section~\ref{subsec:mutations} includes the nine
attack applications released in the same artifact as prior-work benchmark
subjects.

\subsection{Mutation-based Benchmark Construction}
\label{subsec:mutations}

\textbf{Mutation generation.}
Because deployed WebXR applications do not provide ground truth for individual
evidence rules, we construct controlled variants whose interaction behavior can
be inspected and labeled. Following mutation testing~\cite{Papadakis2019Chapter},
we instantiate the three click-manipulation configurations illustrated in
Fig.~\ref{fig:attacks}: visually transparent interception, external covering,
and visual obstruction.

A \emph{single-scenario mutant} introduces one of these configurations into a
seed application, whereas a \emph{composite mutant} combines multiple
mutations so that several manifestations may coexist in the same application.
Following higher-order mutation testing~\cite{Jia2009Higher}, the composite
variants allow us to evaluate detection when the studied behaviors are not
isolated.

The mutations modify scene and interaction properties involved in these
configurations, including object placement, visibility, raycaster eligibility,
and event behavior. Each generated variant is required to remain executable,
expose a reachable interaction target, and produce observable interaction
behavior. We also vary the spatial arrangement among variants derived from the
same seed.

For each of the 16 showcase seeds, we generate 32 variants: 20
single-scenario variants and 12 composite variants. This yields 512
systematically generated mutants. We further include nine attack applications
released with the artifact of Mukherjee et
al.~\cite{mukherjee2025shadowed}. The resulting benchmark therefore contains
521 applications in total.

\textbf{Ground-truth annotation.}
Ground truth is assigned to benchmark-designated targets rather than to every
object that may be affected indirectly by a mutation. Two authors
independently inspect each benchmark application and annotate, for each
designated target, the instantiated configuration and the evidence rules
supported by its observed behavior. Disagreements are reviewed by a third
author. The resulting labels therefore support a strict target-specific
evaluation: collateral interaction paths involving nearby objects are not
automatically relabeled as positive target--rule trials.

\textbf{Evaluation unit.}
We use a \emph{target--rule trial} as the unit of analysis. A target instance
denotes an object in a particular application variant; the same object
identifier appearing in different variants is treated as a different target
instance because its surrounding scene and interaction behavior may differ.
For each target, we construct four binary trials, one for each evidence rule in
Section~\ref{subsec:rules}. A trial is labeled positive when the annotation
associates the target with the corresponding rule and negative otherwise.

The 521 benchmark applications contain 1,228 target instances, yielding
4,912 target--rule trials. Of these, 1,551 are labeled positive and 3,361
negative. The positive trials consist of 385 \texttt{R1}, 392 \texttt{R2},
384 \texttt{R3}, and 390 \texttt{R4} trials. This benchmark is designed to
measure whether \textsc{ClickGuard} recovers the annotated runtime evidence
patterns under controlled conditions. Because the proportion of positive cases
is determined by benchmark construction, it does not estimate the prevalence
of click-manipulation risks in deployed WebXR applications.

\subsection{External Deployed Applications}
\label{subsec:external_apps}

The controlled benchmark provides rule-level ground truth, but it does not
capture all conditions encountered by applications deployed on the Web. We
therefore collect a separate set of publicly hosted A-Frame applications to
evaluate whether \textsc{ClickGuard} can execute its analysis on unmodified,
externally hosted WebXR applications.

We collect applications from public WebXR directories, including WebVR
Directory~\cite{WebVRDir37:online}, the A-Frame Awesome
Archive~\cite{AwesomeAFrameArchive:online}, Dmnshd~\cite{Dmnshd:online},
heyVR~\cite{HeyVR:online}, and VR Sites~\cite{VRSites:online}. After removing
duplicate URLs and excluding one application that remained persistently
unavailable during collection, we retain 64 deployed applications.
\textsc{ClickGuard} analyzes these applications without modifying their source
code and relies only on behavior observable through the instrumented browser.
Because these applications do not provide rule-level ground truth, they are
used to evaluate analysis completion and examine runtime findings rather than
to compute detection precision or recall.

%% file: tex/Evaluation.tex
\section{Experimental Design}
\label{sec:exp}

We implement \textsc{ClickGuard} in \texttt{Node.js}, comprising 2,136 physical
lines of \texttt{TypeScript} and \texttt{JavaScript}. The \texttt{TypeScript}
modules implement state exploration, Navcat integration, and evidence
interpretation, while an injected \texttt{JavaScript} monitor observes
A-Frame and \texttt{Three.js} runtime behavior through Chromium launched by
Playwright~\cite{playwright2026}. We evaluate \textsc{ClickGuard} on our controlled benchmark of 521
mutant applications,  exploration ablation using 18 selected subjects, and
64 publicly deployed A-Frame applications to assess detection effectiveness,
the contribution of event-driven exploration, and the feasibility of applying
the analysis to real-world WebXR applications.

\begin{itemize}

\item \textbf{RQ1:}
How effectively does \textsc{ClickGuard} detect labeled runtime evidence
patterns in the controlled benchmark?

\item \textbf{RQ2:}
How do navigation, entity rediscovery, and state-qualified interaction
history contribute to exposing pose- and state-dependent
click-manipulation risks?

\item \textbf{RQ3:}
Can \textsc{ClickGuard} analyze publicly deployed A-Frame WebXR
applications and produce traceable runtime findings?

\end{itemize}

\subsection{Experiment Setup}

\textbf{\textsc{ClickGuard} configuration.}
\textsc{ClickGuard} runs on \texttt{Node.js} v22.20.0 and uses
Playwright v1.62.1 with its bundled Chromium browser in headed mode.
The controlled benchmark and ablation subjects are served locally, whereas
the deployed applications in RQ3 are analyzed through their public URLs.
All runs use a $1280\times720$ viewport, a 60-second page-load timeout, and
a 30-second timeout for A-Frame scene initialization. Applications exhibiting
timer- or delay-driven behavior are given up to 70 seconds for temporal
exploration; otherwise, exploration terminates when no further interaction is
available.

\textbf{Experimental environment.}
All experiments run on a 64-bit Windows 10 Pro host (version 22H2,
build 19045) with an Intel Core i7-11800H processor, 32~GiB of memory,
and an NVIDIA GeForce RTX 3060 Laptop GPU.

\subsection{Evaluation Metrics}

We use separate metrics for detection, exploration, and deployed-application
analysis.

\textbf{Detection metrics.}
For each target--rule trial in Section~\ref{subsec:mutations}, a positive
trial is counted as a true positive ($\mathrm{TP}$) when \textsc{ClickGuard}
reports the expected rule and as a false negative ($\mathrm{FN}$) otherwise.
A negative trial is counted as a false positive ($\mathrm{FP}$) when the rule
is reported and as a true negative ($\mathrm{TN}$) otherwise. We report
precision, recall, accuracy, and F1 score.

\textbf{Exploration metrics.}
\emph{Entity--action coverage} ($\mathrm{EAC}$) measures the fraction of
labeled reachable entity--action pairs exercised during a run, while
\emph{full-coverage rate} ($\mathrm{FCR}$) is the fraction of repeated runs
that achieve $\mathrm{EAC}=100\%$.
For stateful subjects, \emph{state-transition coverage} ($\mathrm{STC}$)
measures the fraction of labeled state transitions observed in the execution
trace. We additionally report \emph{time to first true positive}
($\mathrm{TTFP}$), \emph{time to coverage completion} ($\mathrm{TCO}$), and
\emph{total completion time} ($\mathrm{TCT}$), which respectively measure the
time to the first matching finding, the last newly covered labeled objective,
and completion of the full analysis.

\textbf{Deployed-application metrics.}
For RQ3, we report analysis completion, execution time, and the runtime
findings produced from the observed interaction traces.

\subsection{RQ1: Detection Effectiveness}
\label{subsec:rq1}

\begin{table}[!t]
    \caption{Detection effectiveness of \textsc{ClickGuard} on the controlled benchmark.}
    \label{tab:detection_effective}
    \centering
    \footnotesize
    \resizebox{\columnwidth}{!}{%
    \begin{tabular}{@{}ccccccccc@{}}
        \toprule
        \textbf{Rule} & \textbf{TP} & \textbf{FP} & \textbf{FN} & \textbf{TN}
        & \textbf{Precision} & \textbf{Recall} & \textbf{Accuracy} & \textbf{F1} \\
        \midrule
        % R1 & 383 & 19 & 2 & 824 & 95.27\% & 99.48\% & 98.29\% & 97.33\% \\
        % R2 & 387 & 28 & 5 & 808 & 93.25\% & 98.72\% & 97.31\% & 95.92\% \\
        % R3 & 376 & 7  & 8 & 837 & 98.21\% & 97.92\% & 98.78\% & 98.04\% \\
        % R4 & 382 & 11 & 8 & 827 & 97.20\% & 97.95\% & 98.45\% & 97.57\% \\
        % \midrule
        % \textbf{Overall}
        % & \textbf{1,528} & \textbf{65} & \textbf{23} & \textbf{3,296}
        % & \textbf{95.92\%} & \textbf{98.52\%}
        % & \textbf{98.21\%} & \textbf{97.20\%} \\
        R1 & 383 & 19 & 2 & 824 & 95.27\% & 99.48\% & 98.29\% & 97.33\% \\
        R2 & 387 & 17 & 5 & 819 & 95.79\% & 98.72\% & 98.21\% & 97.24\% \\
        R3 & 376 & 7  & 8 & 837 & 98.17\% & 97.92\% & 98.78\% & 98.04\% \\
        R4 & 382 & 0  & 8 & 838 & 100.00\% & 97.95\% & 99.35\% & 98.96\% \\
        \midrule
        \textbf{Overall}
        & \textbf{1,528} & \textbf{43} & \textbf{23} & \textbf{3,318}
        & \textbf{97.26\%} & \textbf{98.52\%}
        & \textbf{98.66\%} & \textbf{97.89\%} \\
        \bottomrule
    \end{tabular}%
    }
    \vspace{-0.3cm}
\end{table}

RQ1 evaluates the end-to-end detection effectiveness of \textsc{ClickGuard},
with exploration, runtime evidence collection, and evidence interpretation all
enabled. Table~\ref{tab:detection_effective} shows that \textsc{ClickGuard} correctly
reports 1,528 of the 1,551 positive trials and misses 23, yielding 98.52\%
recall. Among the 3,361 negative trials, it reports 43 false positives and
correctly rejects 3,318, resulting in 97.26\% precision and 97.89\% F1.
Across individual rules, recall ranges from 97.92\% to 99.48\%, while
precision ranges from 95.27\% to 100.00\%.

Across the 19 unmodified seed applications, \textsc{ClickGuard} reports no
\texttt{R1}--\texttt{R4} findings, providing a clean-subject sanity check for
the four evidence rules.

The 43 false positives consist of 19 \texttt{R1}, 17 \texttt{R2},
and 7 \texttt{R3} trials; no \texttt{R4} false positives are observed.
All the findings arise from spatial proximity in composite layouts. When the
scanner interacts with an injected target, its ray may first reach a nearby
object. The interaction trace then records the event, receiver, and subsequent
rule evidence for that object. In 36 findings, this object is a nearby
first-party control that is not a mutation-designated target. In the remaining
7 findings, it is a third-party receiver belonging to a nearby injected attack
group. In both cases, the finding reflects an interaction path created by nearby
injected objects; the target--rule evaluation nevertheless counts it as a
false positive because the corresponding target--rule pair is not labeled
positive. Thus, the reported precision is defined with respect to the
benchmark's target-specific labels, and some counted false positives correspond
to collateral interaction paths rather than arbitrary runtime reports.

The 23 false negatives consist of 2 \texttt{R1}, 5 \texttt{R2},
8 \texttt{R3}, and 8 \texttt{R4} trials.
Of these, 15 misses are caused by geometric proximity between the injected attack target and an ordinary first-party control. Across the reachable poses exercised by \textsc{ClickGuard}, the
raycast receiver is the ordinary control or the background rather than the
third-party receiver.
The remaining 8 misses arise when interactions with one injected
target activate another injected target. The subsequent synthetic click or
interaction-associated cross-origin request is consequently recorded for the
other target, rather than for the scanner-designated target of the labelled
trial.

\summary{
On the controlled benchmark, \textsc{ClickGuard} achieves 97.26\% precision
and 98.52\% recall in detecting labeled runtime evidence patterns.
}

\subsection{RQ2: Exploration Component Ablation}
\label{subsec:rq2}

RQ2 isolates the contribution of \textsc{ClickGuard}'s exploration
capabilities while keeping runtime monitoring and evidence interpretation
unchanged.

\begin{table*}[!ht]
\caption{Exploration effectiveness of five configurations on 18 mutant applications from six seed applications.}
\label{tab:exploration_effectiveness}
\centering
\scriptsize
\scalebox{1}{
\begin{tabularx}{\textwidth}{@{}cl*{7}{>{\centering\arraybackslash}X}@{}}
    \toprule
    \textbf{Category} & \textbf{Configuration}
    & \textbf{EAC} & \textbf{FCR} & \textbf{STC}
    & \textbf{Recall} & \mbox{\textbf{TTFP (s; $n/N$)}}
    & \textbf{TCO (s; $n/N$)} & \textbf{TCT (s)} \\
    \midrule
    
    \multirow{5}{*}{\emph{static}}
    & \textsc{Static-Once}       & 100.0\% & 100.0\% & -- & 100.0\%
    & \mbox{0.42 {\tiny(18/18)}} & \mbox{0.44 {\tiny(18/18)}} & 4.96 \\
    & \textsc{w/o Rediscovery}   & 100.0\% & 100.0\% & -- & 100.0\%
    & \mbox{0.29 {\tiny(18/18)}} & \mbox{0.58 {\tiny(18/18)}} & 9.55 \\
    & \textsc{w/o Navigation}    & 100.0\% & 100.0\% & -- & 100.0\%
    & \mbox{0.42 {\tiny(18/18)}} & \mbox{0.71 {\tiny(18/18)}} & 10.33 \\
    & \textsc{w/o State-History} & 100.0\% & 100.0\% & -- & 100.0\%
    & \mbox{0.31 {\tiny(18/18)}} & \mbox{0.31 {\tiny(18/18)}} & 9.31 \\
    & \cellcolor{tablegray}\textsc{ClickGuard}
    & \cellcolor{tablegray}100.0\%
    & \cellcolor{tablegray}100.0\%
    & \cellcolor{tablegray}--
    & \cellcolor{tablegray}100.0\%
    & \cellcolor{tablegray}\mbox{0.30 {\tiny(18/18)}}
    & \cellcolor{tablegray}\mbox{0.59 {\tiny(18/18)}}
    & \cellcolor{tablegray}10.60 \\
    \midrule
    
    \multirow{5}{*}{\emph{spatial}}
    & \textsc{Static-Once}       & 50.0\% & 50.0\% & -- & 50.0\%
    & \mbox{0.42 {\tiny(9/18)}}  & \mbox{0.43 {\tiny(9/18)}}  & 2.92 \\
    & \textsc{w/o Rediscovery}   & 100.0\% & 100.0\% & -- & 100.0\%
    & \mbox{1.25 {\tiny(18/18)}} & \mbox{1.97 {\tiny(18/18)}} & 11.02 \\
    & \textsc{w/o Navigation}    & 50.0\% & 50.0\% & -- & 50.0\%
    & \mbox{0.43 {\tiny(9/18)}}  & \mbox{0.68 {\tiny(9/18)}}  & 9.29 \\
    & \textsc{w/o State-History} & 100.0\% & 100.0\% & -- & 100.0\%
    & \mbox{1.25 {\tiny(18/18)}} & \mbox{1.25 {\tiny(18/18)}} & 9.99 \\
    & \cellcolor{tablegray}\textsc{ClickGuard}
    & \cellcolor{tablegray}100.0\%
    & \cellcolor{tablegray}100.0\%
    & \cellcolor{tablegray}--
    & \cellcolor{tablegray}100.0\%
    & \cellcolor{tablegray}\mbox{1.27 {\tiny(18/18)}}
    & \cellcolor{tablegray}\mbox{2.00 {\tiny(18/18)}}
    & \cellcolor{tablegray}10.84 \\
    \midrule
    
    \multirow{5}{*}{\emph{stateful}}
    & \textsc{Static-Once}       & 0.0\% & 0.0\% & 5.6\% & 0.0\%
    & \mbox{-- {\tiny(0/18)}}    & \mbox{3.13 {\tiny(2/18)}}  & 11.13 \\
    & \textsc{w/o Rediscovery}   & 0.0\% & 0.0\% & 8.3\% & 0.0\%
    & \mbox{-- {\tiny(0/18)}}    & \mbox{4.38 {\tiny(3/18)}}  & 43.61 \\
    & \textsc{w/o Navigation}    & 50.0\% & 50.0\% & 58.3\% & 50.0\%
    & \mbox{1.89 {\tiny(9/18)}}  & \mbox{2.21 {\tiny(12/18)}} & 48.19 \\
    & \textsc{w/o State-History} & 50.0\% & 50.0\% & 58.3\% & 50.0\%
    & \mbox{1.72 {\tiny(9/18)}}  & \mbox{2.23 {\tiny(12/18)}} & 43.72 \\
    & \cellcolor{tablegray}\textsc{ClickGuard}
    & \cellcolor{tablegray}100.0\%
    & \cellcolor{tablegray}100.0\%
    & \cellcolor{tablegray}100.0\%
    & \cellcolor{tablegray}100.0\%
    & \cellcolor{tablegray}\mbox{11.89 {\tiny(18/18)}}
    & \cellcolor{tablegray}\mbox{36.46 {\tiny(18/18)}}
    & \cellcolor{tablegray}47.11 \\
    \midrule
    
    \multirow{5}{*}{\textsc{Overall}}
    & \textsc{Static-Once}       & 50.0\% & 50.0\% & 5.6\% & 50.0\%
    & \mbox{0.42 {\tiny(27/54)}} & \mbox{0.62 {\tiny(29/54)}} & 6.34 \\
    & \textsc{w/o Rediscovery}   & 66.7\% & 66.7\% & 8.3\% & 66.7\%
    & \mbox{0.77 {\tiny(36/54)}} & \mbox{1.52 {\tiny(39/54)}} & 21.39 \\
    & \textsc{w/o Navigation}    & 66.7\% & 66.7\% & 58.3\% & 66.7\%
    & \mbox{0.79 {\tiny(36/54)}} & \mbox{1.17 {\tiny(39/54)}} & 22.60 \\
    & \textsc{w/o State-History} & 83.3\% & 83.3\% & 58.3\% & 83.3\%
    & \mbox{0.97 {\tiny(45/54)}} & \mbox{1.14 {\tiny(48/54)}} & 21.01 \\
    & \cellcolor{tablegray}\textsc{ClickGuard}
    & \cellcolor{tablegray}100.0\%
    & \cellcolor{tablegray}100.0\%
    & \cellcolor{tablegray}100.0\%
    & \cellcolor{tablegray}100.0\%
    & \cellcolor{tablegray}\mbox{4.49 {\tiny(54/54)}}
    & \cellcolor{tablegray}\mbox{13.01 {\tiny(54/54)}}
    & \cellcolor{tablegray}22.85 \\
    \bottomrule
\end{tabularx}
}
\end{table*}

\textbf{Ablation Design.}
We compare the full \textsc{ClickGuard} configuration with one static baseline
and three component ablations. \textsc{Static-Once} explores only the initial
scene and executes initially discovered actions once, without navigation or
subsequent entity discovery. \textsc{w/o Rediscovery} disables discovery of
newly available entities after interactions or state changes.
\textsc{w/o Navigation} removes reachability-aware movement and pose
selection. \textsc{w/o State-History} removes state-qualified interaction
history, preventing previously considered interactions from becoming eligible
again after a state change. All configurations use the same subjects, browser
configuration, interaction budget, and repetition count.

We select 18 mutant applications from the benchmark to exercise three primary
exploration requirements: \emph{static}, \emph{spatial}, and
\emph{stateful}. Each category contains six subjects derived from two seed
applications. Static subjects expose their labeled targets in the initial
scene; spatial subjects require movement to a reachable interaction pose; and
stateful subjects expose an interaction opportunity only after preceding
actions change the application state. These categories denote the primary
exploration requirement and are not necessarily mutually exclusive. Each
subject is executed three times under each configuration. This is a purposive selection designed to exercise the corresponding
exploration requirements rather than a random or representative sample of
WebXR applications. The ablation therefore evaluates whether each capability
is necessary under the conditions for which it is designed, rather than how
frequently such conditions occur in deployed applications.

\textbf{Coverage and Runtime.}
\revise{
Table~\ref{tab:exploration_effectiveness} summarizes the results across the
three exploration conditions. For $\mathrm{TTFP}$ and $\mathrm{TCO}$, values
are conditional means; the parenthesized $(n/N)$ reports the number of
completed runs with a defined timestamp over all completed runs in the
corresponding category. $\mathrm{TTFP}$ is defined only for runs with a
matching true positive, whereas $\mathrm{TCO}$ is defined only for runs that
produce at least one observed labelled entity--action, state transition,
or risk instance in the benchmark.
}

% Table~\ref{tab:exploration_effectiveness} shows that 
All configurations reach
the labeled targets in the static subjects, where neither navigation nor a
state transition is required. \textsc{ClickGuard} takes slightly longer in
these cases because it still maintains the event-driven state model and
state-qualified interaction history, although these capabilities do not
increase coverage for static subjects.

Navigation becomes necessary in the spatial subjects. \textsc{ClickGuard}
achieves 100.0\% EAC, FCR, and recall, whereas
\textsc{w/o Navigation} reaches only 50.0\% on each metric, because the
missed targets require movement to an appropriate interaction pose.

The largest differences appear in the stateful subjects.
\textsc{Static-Once} and \textsc{w/o Rediscovery} achieve 0.0\% EAC and
recall because they cannot incorporate interaction opportunities exposed after
state changes. \textsc{w/o Navigation} and
\textsc{w/o State-History} each reach 50.0\% EAC and recall and 58.3\% STC,
whereas the full configuration reaches 100.0\% on all four coverage metrics.

Across the selected subjects, the full configuration therefore reaches every
labeled interaction opportunity and risk target within the execution budget.
Its overall TCT is 22.85~s, close to the dynamic ablations, while achieving
higher coverage of pose- and state-dependent interactions. On the stateful
subjects, the full configuration also has larger TTFP and TCO values, but
these runs reach all labeled state transitions and risks, whereas the ablated
configurations terminate with only partial coverage.

\summary{
On the selected subjects, navigation, entity rediscovery, and state-qualified
interaction history enable \textsc{ClickGuard} to expose interaction
opportunities that simpler exploration strategies miss.
}

\subsection{RQ3: Real-World Applicability}
\label{subsec:rq3}

\textbf{Deployment Study.}
We run \textsc{ClickGuard} on the 64 publicly hosted A-Frame applications in
Section~\ref{subsec:external_apps}, accessing each application through its
deployed URL. For each run, we record analysis completion, execution time, and
reported findings.

\textbf{Analysis Completion and Runtime.}
\textsc{ClickGuard} successfully initializes, explores, and completes analysis
for 63 of the 64 applications (98.4\%). The remaining application loads the
A-Frame runtime and scene element, but its scene never becomes ready because
remotely hosted 3D-model and audio assets repeatedly fail or time out.
Across the 63 completed analyses, exploration takes 38.99~s on average
(median 25.2~s; standard deviation 33.0~s). Across the 63 completed applications, \textsc{ClickGuard} discovers 80 actionable entity--action pairs and exercises 521 interactions
across 974 observed states. 
Of the 63 completed applications, 35 expose at least one supported interaction during analysis, whereas the remaining provide only movement and gaze interactions.
% Navigation limitations in some applications restrict reachability-based entity interaction, but do not prevent scene-level analysis or movement and gaze exploration.
% 51 of the 63 applications expose at least one supported interaction during analysis, c

\begin{figure}[!t]
    \centering
    \includegraphics[width=\columnwidth]{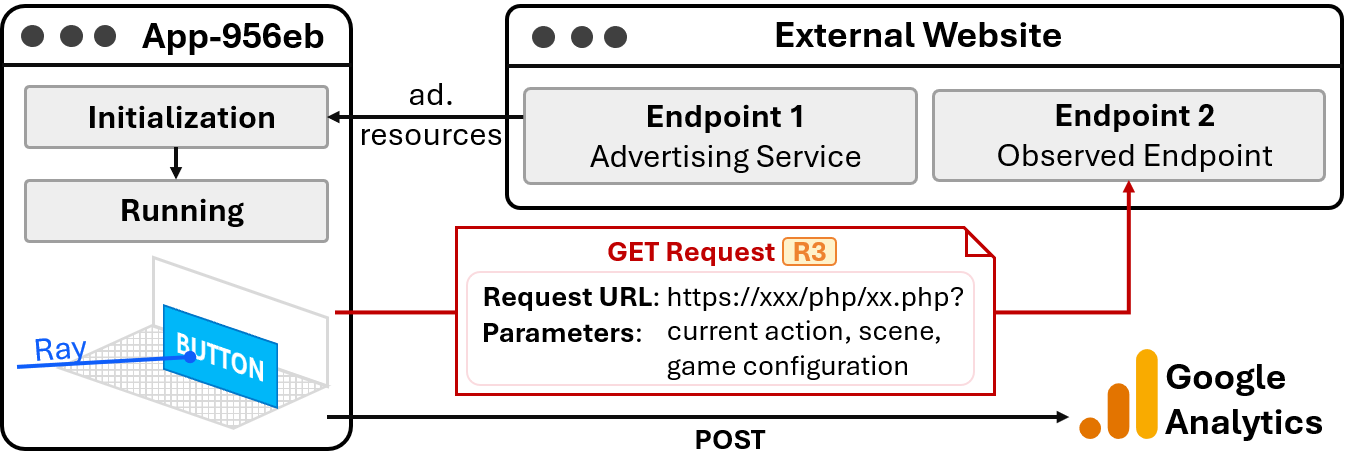}
    \caption{Interaction-associated cross-origin communication observed in
    \texttt{App-956eb}.}
    \label{fig:real_example}
    \vspace{-0.5cm}
\end{figure}

\textbf{Observed Runtime Finding.}
Figure~\ref{fig:real_example} shows an \texttt{R3} finding observed in
\texttt{App-956eb}\footnote{We use the first five characters of the MD5 digest
of the application's name to avoid directly identifying the deployed
application.}. During initialization, the application retrieves visible
in-scene advertisements, advertisement configuration, and images from an
external provider. When the scanner exercises a button in the scene, the
interaction triggers a cross-origin \texttt{GET} request to another endpoint
operated by the same provider. The request contains interaction-dependent action, scene, and
game-configuration values. The monitor also observes a Google Analytics
collection request after the interaction. The cross-origin \texttt{GET}
request receives no response, possibly because the endpoint was unavailable
at the time of measurement; this does not affect the observed outgoing
transmission or its association with the exercised interaction. This trace
satisfies \texttt{R3} because the interaction is associated with a
cross-origin request that is not reflected in its visible local outcome.
The request record carries the identifier assigned to the exercised button
interaction, directly linking the cross-origin request to that root
interaction in the runtime trace. This trace satisfies \texttt{R3}; it does
not, however, establish malicious intent, how the recipient uses the
transmitted data, or whether the communication violates user consent.

\summary{
\textsc{ClickGuard} completes analysis for 63 of 64 publicly deployed
A-Frame applications and produces a traceable real-world
interaction-to-network finding.
}

%% file: tex/discussion.tex
\section{Discussion and Threats to Validity}
\label{sec:discussion}

\subsection{Implications of Our Findings} 
The results show that WebXR click-manipulation risks can be characterized as runtime inconsistencies among the explorer-designated target, visually presented entity, and raycast receiver. \textsc{ClickGuard} provides traceable evidence by linking these discrepancies with subsequent event behavior and interaction-associated network effects. On the controlled benchmark, its four rules recover 1,528 of 1,551 labeled
positive target--rule trials, achieving 97.26\% precision and 98.52\% recall.The remaining errors are concentrated in interactions affected by composite
layouts: 15 false negatives arise when geometric proximity changes the
raycast receiver, while eight result from cross-target activation. The false
positives similarly reflect collateral interaction paths involving nearby
controls or injected groups.

The ablation results show that navigation, entity rediscovery, and state-qualified interaction history each improve exploration. Navigation reaches pose-dependent targets, rediscovery incorporates opportunities exposed after state changes, and state-qualified history revisits actions in new contexts. Together, these capabilities enable the full configuration to reach all offline-labeled interactions, transitions, and risks in the selected subjects.

The public-application study demonstrates the operational feasibility of applying \textsc{ClickGuard} to deployed A-Frame applications. It completes runtime analysis for 63 of 64 public applications and records one interaction-associated cross-origin request. The resulting trace links an exercised interaction, observed target relations, and subsequent communication, supporting click-manipulation risk assessment.
This trace establishes temporal and causal evidence available to the monitor, but not whether the communication is deceptive, malicious, or unexpected by the user.

\subsection{Threats to Validity}

\textbf{Construct validity.} \textsc{ClickGuard} systematically explores reachable scene actions and uses the explorer-selected target as a reproducible reference for the intended target. Its four rules detect previously defined WebXR click-manipulation risk manifestations by examining the consistency among the scanner-designated target, visible target, and raycast receiver, together with subsequent network effects. Reported findings provide traceable runtime evidence for application-specific assessment, although similar network evidence may arise from benign advertising or analytics functions. Risk manifestations based on additional interaction mechanisms or scene properties remain directions for future work.

% \textbf{Construct validity.} The evidence model captures observable risk manifestations rather than developer intent. Target inconsistencies or cross-origin requests can also be benign, and risks implemented through unobserved scene properties or interaction mechanisms may be missed. We therefore interpret findings as traceable risk evidence requiring contextual assessment, not as definitive proof of an attack.

\textbf{Internal validity.} Browser scheduling, asynchronous asset loading, network availability, and exploration order can affect observable interactions. We fix the experimental environment, browser configuration, budgets, and timeouts; repeat each RQ2 configuration three times; and retain traces and mutation manifests for inspection.

\textbf{External validity.} Our subjects use A-Frame and supported gaze, click, and grab interactions under a desktop browser configuration. Results may not generalize to other frameworks, proprietary engines, headset-specific input stacks, or unsupported modalities. Moreover, mutation-based benchmarks provide controlled labels but may not capture the diversity or evasiveness of real-world risks~\cite{just2014mutants}.

\textbf{Comparative validity.} No existing detector was evaluated on the same WebXR applications and target--rule labels. The RQ1 results therefore establish performance on our controlled benchmark, not superiority over prior clickjacking detectors or XR testing systems.
% \textbf{Internal validity.} \textsc{ClickGuard} operationalizes intent as the target designated by the explorer, which enables reproducible comparison but may differ from a human user's intent. Browser scheduling, asynchronous asset loading, and exploration order can also affect observable interactions. We fix the environment, budgets, and timeouts, repeat each RQ2 configuration three times, and retain traces and mutation manifests for inspection.

% \textbf{External validity.} Our subjects use A-Frame and supported gaze, click, and grab interactions; results may not generalize to other frameworks, proprietary engines, headset-specific input stacks, or unsupported modalities. Moreover, mutation-based benchmarks provide controlled labels but may not capture the diversity or evasiveness of real-world risks~\cite{just2014mutants}.

% \textbf{Comparative validity.} No existing detector was evaluated on the same WebXR applications and target--rule labels. The RQ1 results therefore establish performance on our controlled benchmark, not superiority over prior clickjacking detectors.

%% file: tex/relatedwork.tex
\section{Related Work}
\label{sec:related_work}

\textbf{WebXR advertising and immersive UI security.} Immersive-system security research has examined the integrity of rendered output and spatial input~\cite{roesner2014security,lebeck2017securing}. AdCube identifies advertising attacks enabled by shared WebVR scenes, including gaze- and controller-cursor jacking, and confines third-party ads through spatial restrictions and script sandboxing~\cite{lee2021adcube}. Mukherjee et al. subsequently characterize security-sensitive WebXR UI properties, organize attacks such as clickjacking, visual overlapping, and sequential rendering into a broader taxonomy, and evaluate their effects on users~\cite{mukherjee2025shadowed,mukherjee2025towards}. Related studies further examine perceptual manipulation and user responses in immersive interfaces~\cite{cheng2024user,cheng2023perceptual} and audit network traffic and privacy disclosures in VR applications~\cite{trimananda2022ovrseen}. These works establish the threat model and its user impact, but focus on attack characterization, human effects, or publisher-side confinement rather than automated runtime detection in deployed applications.
% \compress{\textbf{WebXR advertising and immersive UI security.} Prior work studies rendered-output and spatial-input integrity~\cite{roesner2014security,lebeck2017securing}. AdCube identifies gaze- and controller-cursor jacking in shared WebVR scenes and confines third-party ads through spatial restrictions and script sandboxing~\cite{lee2021adcube}. Mukherjee et al. characterize WebXR UI attacks, including clickjacking, visual overlapping, and sequential rendering, and study their user effects~\cite{mukherjee2025shadowed,mukherjee2025towards}. Other studies examine perceptual manipulation and user responses~\cite{cheng2024user,cheng2023perceptual} or audit VR network traffic and privacy disclosures~\cite{trimananda2022ovrseen}. This work establishes the threat and its impact, but does not provide automated runtime detection in deployed applications.}

\textbf{XR scene exploration and testing.} Empirical studies show that WebXR and Unity-based VR applications exhibit execution-specific testing challenges~\cite{li2020exploratory,rzig2023wild}. Existing XR testing techniques automate interaction execution and functional testing~\cite{bierbaum2003automated,prada2020agent,souza2018functional,wang2022vrtest}, improve scene exploration through navigation and state-aware models~\cite{wang2023vrguide,zhu2025vrexplorer,gu2026automated}. Other analyses detect stereoscopic visual inconsistencies or explore applications for sensitive data flows~\cite{li2024less,kim2025autovr}. These techniques determine which interactions can be reached and exercised, but do not reconstruct whether a visually presented object differs from the raycast receiver or connect that discrepancy to synthetic events and external effects.
% \compress{\textbf{XR scene exploration and testing.} Studies identify execution-specific testing challenges in WebXR and Unity VR~\cite{li2020exploratory,rzig2023wild}. XR techniques automate interaction and functional testing~\cite{bierbaum2003automated,prada2020agent,souza2018functional,wang2022vrtest} and improve navigation- and state-aware exploration~\cite{wang2023vrguide,zhu2025vrexplorer,gu2026automated}. Other work detects stereoscopic inconsistencies or explores sensitive data flows~\cite{li2024less,kim2025autovr}. These techniques exercise reachable interactions, but do not link visual-target/raycast discrepancies to synthetic events and external effects.}

\textbf{UI-redressing detection in conventional interfaces.} Web clickjacking research studies context-integrity defenses, automated detection, and defense bypasses~\cite{huang2012clickjacking,balduzzi2010clickjacking,takamatsu2015detection,lekies2012fragility}, while mobile attacks such as Cloak and Dagger and TapTrap exploit overlays and temporally changing windows~\cite{fratantonio2017cloak,beer2025taptrap}. These approaches reason primarily about two-dimensional elements, frames, windows, or fixed screen coordinates. They therefore do not capture viewpoint-dependent depth, three-dimensional occlusion, raycaster eligibility, or movement-dependent interaction delivery in WebXR scenes.
% \compress{\textbf{UI-redressing detection in conventional interfaces.} Web clickjacking work studies context-integrity defenses, detection, and defense bypasses~\cite{huang2012clickjacking,balduzzi2010clickjacking,takamatsu2015detection,lekies2012fragility}; mobile attacks such as Cloak and Dagger and TapTrap exploit overlays and changing windows~\cite{fratantonio2017cloak,beer2025taptrap}. These approaches model 2D elements, frames, windows, or screen coordinates, not WebXR's viewpoint-dependent depth, 3D occlusion, raycaster eligibility, and movement-dependent interaction delivery.}

\textbf{Research gap.} Prior work separately establishes WebXR click-manipulation threats, provides XR exploration strategies, and detects UI redressing in 2D interfaces. What remains missing is a dynamic analysis that combines state-aware exploration with cross-layer evidence relating the scanner-designated target, visual target, actual raycast receiver, and post-interaction effects. \textsc{ClickGuard} addresses this gap for A-Frame WebXR applications.
% Overall, prior work either demonstrates immersive UI attacks, improves XR exploration, or analyzes 2D web clickjacking. \textsc{ClickGuard} bridges these lines of work through a runtime evidence model that relates event-driven application states, scanner-designated targets, visual presentation, raycast receivers, and post-interaction effects.